\documentclass[journal]{IEEEtran}
\onecolumn
\usepackage{amsmath}        
\usepackage{empheq}
\usepackage{mathtools}      
\usepackage{amssymb}        
\usepackage{mathrsfs}       
\usepackage{stmaryrd}       
\usepackage{bm}             
\usepackage{amsfonts}       
\usepackage{physics}		
\usepackage{cite}           
\usepackage{url}            
\usepackage{hyperref}       

\usepackage{enumitem}       

\usepackage{amsthm}         
\usepackage{nicematrix}     
\usepackage{geometry}
\usepackage{spalign}
\usepackage{booktabs}   
\usepackage{subcaption}
\usepackage{threeparttable}
\usepackage{multirow}

\theoremstyle{plain}
\newtheorem{theorem}{Theorem}[section]
\newtheorem{lemma}[theorem]{Lemma}

\theoremstyle{definition}

\newcommand\setnd[1]{\qty{#1}}
\newcommand\floor[1]{\left\lfloor {#1} \right\rfloor}

\newcommand\card[1]{\left|{#1}\right|}

\newcommand\CC{\mathbb{C}}
\newcommand\RR{\mathbb{R}}
\newcommand{\LL}{\mathcal{L}}

\newcommand{\EE}{\mathcal{E}}

\newcommand{\defeq}{\coloneq}

\DeclareMathOperator{\wt}{\mathrm{wt}}

\makeatletter  
\let\oldtheequation\theequation
\renewcommand\tagform@[1]{\maketag@@@{\ignorespaces#1\unskip\@@italiccorr}}
\renewcommand\theequation{(\oldtheequation)}
\makeatother   

\title{Scott-Type Bounds for Approximate $k$-Uniform States}
\author{Yu Ning
\thanks{Y. Ning is with School of Physical and Mathematical Science, 
	Nanyang Technological University, Singapore 637371 
	(email:yu.ning@ntu.edu.sg)
}
}
\begin{document}
\maketitle

\begin{abstract}
A $k$-uniform state is a pure state whose $k$-party reduced density matrices are
all equal to the maximally mixed state. $k$-uniform states are important objects
in quantum information theory and have been thoroughly studied in the
literature. However, $k$-uniform states may neither exist for certain
parameters,  nor be exactly realized in physical experiments even when they
exist. These limitations motivated a relaxation of $k$-uniform states, namely
approximate $k$-uniform states, whose $k$-party reduced density matrices are all
sufficiently close to the maximally mixed state. Yet, approximate
$k$-uniform states may still not exist for certain parameters, even if they
satisfy a relaxed condition. In this paper, we study the non-existence of
approximate $k$-uniform states by extending the Scott-type bound for $k$-uniform
states to approximate $k$-uniform states.
\end{abstract}

\section{Introduction}
\label{sec:introduction}
A pure state in $(\CC^q)^{\otimes n}$ is \emph{$k$-uniform} if all of its
$k$-party reduced density matrices equal the maximally mixed state
\cite{Scott2004}, where maximal entanglement is achieved between every
$k$-by-$(n-k)$ bipartition of the subsystems. As $k$-uniform states are a class
of multipartite highly entangled states, they have been thoroughly studied in
the literature of quantum information theory and underlie a variety of quantum
information tasks including quantum secret sharing \cite{Helwig2012}, and
quantum information masking \cite{Shi2021}. Moreover, a $k$-uniform state in
$(\CC^q)^{\otimes n}$ is equivalent to an $((n,1,k+1))_q$ quantum
error-correcting code \cite{Scott2004}. There are several systematic
constructions of $k$-uniform states in the literature, through classical
error-correcting codes \cite{Calderbank1998,Feng2017}, combinatorial designs
\cite{Goyeneche2014,Goyeneche2015} and graph states
\cite{LC12,LC15,GraphStates}.

One limitation of the notion of $k$-uniform states is that they may never exist.
As a $k$-uniform state is automatically $(k-1)$-uniform, we let $k(n,q)$ denote
the largest $k$ such that there is a $k$-uniform state in $(\CC^q)^{\otimes n}$
for given $n,q$. Then, upper bounds on $k(n,q)$ tell us that $k$-uniform states
can never exist for $k$ exceeding the corresponding bounds for given $n,q$. For
example, a fundamental upper bound on $k(n,q)$ is known as the quantum Singleton
bound, which can also be derived by Schmidt decomposition, stating that $k(n,q)
\le \floor{n/2}$. In other words, the quantum Singleton bound suggests that
$k$-uniform states in $(\CC^q)^{\otimes n}$ never exist when $k > \floor{n/2}$,
and $\floor{n/2}$-uniform states, reaching the quantum Singleton bound, are also
known as absolutely maximally entangled (AME) states. In this line of research,
the shadow bound \cite{Rains1998Shadow,Shi2025} and the Scott-type bound
\cite{Scott2004,Zeng2026ScottType}, provided with stronger upper bounds than the
quantum Singleton bound, on $k(n,q)$ for different $q$ and general $n$. 

Another limitation of the notion of $k$-uniformity is that the exact
realization of $k$-uniform states in physical experiments is impossible due to
inevitable imperfections of quantum systems in the real world. Motivated by
these limitations, Guo et al. \cite{guo2025approximate} introduced the notion
of approximate $k$-uniform states, as a relaxation of the more rigid notion of
(exact) $k$-uniform states. For the notion of approximate $k$-uniformity, we only
require the $k$-party reduced density matrices to be sufficiently close to the
maximally mixed state, instead of exact equality. More precisely, a pure state
in $(\CC^q)^{\otimes n}$ is \emph{$\epsilon$-approximate $k$-uniform}, if all of
its $k$-party reduced density matrices are at distance (relative to the
Hilbert-Schmidt norm) at most $\epsilon$ from the maximally mixed state
\cite{guo2025approximate}. Several basic properties of approximate $k$-uniform
states were also developed in \cite{guo2025approximate}. For example, it was
shown that approximate $k$-uniform states are locally indistinguishable from
their exact counterparts without a sufficiently large number of measurements,
showing that approximate $k$-uniform states can be a good replacement for their
exact counterparts in a realistic sense.

Unfortunately, even the relaxed notion of approximate $k$-uniformity cannot be
fulfilled theoretically for certain parameters. The first result toward this
direction is also derived by Guo et al. \cite{guo2025approximate}, where the
authors extended the shadow inequality for AME states to the case of approximate
AME states, and showed the non-existence of approximate AME states for certain
parameters. 

In this paper, we will continue the research on the non-existence of approximate
$k$-uniform states. Besides the shadow bound, the Scott-type bound
\cite{Scott2004,Zeng2026ScottType} is another well-studied bound on $k$-uniform
states. Naturally, we aim to extend the Scott-type bound to approximate
$k$-uniform states, and thus derive new results on the non-existence of
approximate $k$-uniform states. 

This paper is organized as follows. In \autoref{sec:preliminary}, we recall
basic knowledge concerning (approximate) $k$-uniform states, and introduce the
approach to the Scott-type bounds on (approximate) $k$-uniform states. In
\autoref{sec:approx_scott}, we extend the Scott-type bound to approximate
$k$-uniform states. Finally, \autoref{sec:conclusion} concludes this paper.

\section{Preliminary}
\label{sec:preliminary}
This section is devoted to preliminary knowledge, including the notion of
(approximate) $k$-uniform states, known bounds on (approximate) $k$-uniform
states and quantum enumerators. We also review the approach to the Scott-type
bound developed in \cite{Zeng2026ScottType}, and explain how this approach can
be modified to derive bounds on approximate $k$-uniform states.

\subsection{Approximate $k$-Uniform States}
\label{subsec:known_bounds}
A pure state $\ket{\psi} \in (\CC^q)^{\otimes n}$ is (exact) \emph{$k$-uniform},
if all of its $k$-party reduced density matrices are maximally mixed, that is,
$\tr_{T^\complement}(\ketbra{\psi}) = \frac{I_T}{q^{\card{T}}}$ for all $T
\subset [n] \defeq \setnd{1,2,\dots,n}$ with $\card{T} = k$, where $I_T$ is the
identity operator over the subsystems indexed by $T$ and $T^\complement$ is the
complement of $T$. We denote by $\rho \coloneq \ketbra{\psi}$ the density
matrix, and $\rho_T \coloneq \tr_{T^\complement}(\rho)$ the reduced density
matrix.

However, $k$-uniform states cannot be perfectly realized in physical experiments
and $k$-uniform states of certain parameters do not exist, which leads to the
relaxed notion of approximate $k$-uniform states \cite{guo2025approximate}. More
precisely, a pure state $\ket{\psi} \in (\CC^q)^{\otimes n}$ is an
\emph{$\epsilon$-approximate $k$-uniform state}, if $\tr(\rho_T^2) \le
\frac{1}{q^{\card{T}}} + \epsilon^2$, for all $T \subset [n]$ with $\card{T} =
k$. For an arbitrary quantum state $\rho$ over $(\CC^q)^{\otimes n}$, the value
$\tr(\rho^2)$ is known as the purity of $\rho$, and $\tr(\rho^2) = 1$ if and
only if $\rho$ is a pure state. Purity has the following well-known lower bound
$$
\tr(\rho^2) \ge \frac{1}{q^n},
$$
where equality holds if and only if $\rho = \frac{I}{q^n}$, where $I$ is the
identity operator. Thus, an $\epsilon$-approximate $k$-uniform state $\rho$
satisfies that 
\begin{equation}
	\label{eqn:purity_bound_T}
\frac{1}{q^k} \le \tr(\rho_T^2) \le \frac{1}{q^k} + \epsilon^2,
\end{equation}
for all $T \subset [n]$ with $\card{T} = k$.

For a finite dimensional Hilbert space $V$, we write $\LL(V)$ as the linear
space of linear operators over $V$. $\LL(V)$ is equipped with the
Hilbert-Schmidt inner product 
$$
(A,B) \coloneq \tr(A^\dagger B),
$$
for linear operators $A,B : V \to V$. Relative to this inner product, the
Hilbert-Schmidt norm is induced as 
$$
\norm{A} \coloneq \sqrt{(A,A)} = \sqrt{\tr(A^\dagger A)}.
$$
Then, that $\rho = \ketbra{\psi}$ is an $\epsilon$-approximate $k$-uniform state can
be equivalently expressed as \cite{guo2025approximate}
\begin{equation}
	\label{eqn:norm_def_approximate}	
\norm{\rho_T - \frac{I_T}{q^{\card{T}}}} \le \epsilon
\end{equation}
for all $T \subset [n]$ with $\card{T} = k$, i.e., all $k$-party reduced density
matrices of $\rho$ are at distance at most $\epsilon$ from the maximally mixed
state $\frac{I_T}{q^{\card{T}}}$. By \autoref{eqn:norm_def_approximate}, it is
clear that $0$-approximate $k$-uniform states coincide with exact $k$-uniform
states.

It is known that $\epsilon$-approximate $k$-uniform states in $(\CC^q)^{\otimes
n}$ are also $(\sqrt{q}\epsilon)$-approximate $(k-1)$-uniform states in
$(\CC^q)^{\otimes n}$.

\subsection{Known Bounds on (Approximate) $k$-uniform States}
For given $n,q$, let $k(n,q)$ denote the largest $k$ such that there exists a
$k$-uniform state in $(\CC^q)^{\otimes n}$. We recall some known upper bounds on
$k(n,q)$, and known bounds on approximate $k$-uniform states.

First, by Schmidt decomposition or the quantum Singleton bound
\cite{Grassl2022}, we have that 
\begin{equation}
	\label{eqn:Singleton}
k(n,q) \le \floor{n/2}.
\end{equation}
The quantum Singleton bound implies that $k$-uniform states in $(\CC^q)^{\otimes
n}$ can never exist for $k > \floor{n/2}$. However, $\epsilon$-approximate
$k$-uniform states in $(\CC^q)^{\otimes n}$ may exist for $k > \floor{n/2}$. 
Similarly, by Schmidt decomposition, the 
quantum Singleton bound in \autoref{eqn:Singleton} can be extended to a bound for
approximate $k$-uniform states: if
there is an $\epsilon$-approximate $k$-uniform state in $(\CC^q)^{\otimes n}$,
then $\epsilon^2 \ge \max \setnd{0, \frac{1}{q^{n-k}} - \frac{1}{q^k}}$. In
particular, if $k > n/2$ and $\epsilon < \frac{1}{q^{n-k}} - \frac{1}{q^k}$,
then $\epsilon$-approximate $k$-uniform states in $(\CC^q)^{\otimes n}$ do not
exist.

Scott \cite{Scott2004} further improved the quantum Singleton bound in
\autoref{eqn:Singleton} by $1$, when $n$ is large compared to $q$. Recently,
Scott's bound has been refined to provide sharper estimates for $n$ of different
magnitude compared to $q$ \cite{Ning2025LP,Zeng2026ScottType}.
\begin{theorem}[Scott-type bound \cite{Scott2004,Ning2025LP,Zeng2026ScottType}]
	\label{theorem:generalized_Scott}
For an integer $l \ge 0$, we have $k(n,q) \le \floor{n/2}-1-l$ if 
\begin{equation}
	\label{eqn:threshold_n}
n > \begin{cases}
2(l+1)q^2 + 2(l-1), & n \text{ even}, \\
2(l+1)q^2 + 2(l+1)q + (2l-1), & n \text{ odd}. 
\end{cases}
\end{equation}
\end{theorem}
For $l = 0$, \autoref{theorem:generalized_Scott} recovers exactly the original
bound of Scott \cite{Scott2004}. In this paper, we aim to further extend
\autoref{theorem:generalized_Scott} to a bound for approximate $k$-uniform
states.

\subsection{Quantum Enumerators}
In this section, we review the theory of quantum enumerators which is crucial to
the development of Scott-type bounds for approximate $k$-uniform states in the
following. We will focus on the quantum enumerators of a pure state, and our
notation mainly follows \cite{Huber2018AME}. We also refer to
\cite{Shor1997,Rains1998QuantumWeight}.

Let $\setnd{e_i}_{i \in [q^2]}$, with $e_1$ being the identity operator, be an
orthogonal error basis of $\LL(\CC^q)$ with respect to the Hilbert-Schmidt inner
product, that is, $(e_i,e_j) = \tr(e_i^\dagger e_j) = q\delta_{i,j}$. Consider
the set $\EE$ consisting of all $n$-fold tensor products of elements from this
error basis. Thus, every $E\in\EE$ is of the form
\[
    E=e_{i_1}\otimes e_{i_2}\otimes\cdots\otimes e_{i_n},
\]
where $i_1,\dots,i_n\in [q^2]$. It follows that $\EE$ forms an orthogonal
error basis for $\LL\qty((\CC^q)^{\otimes n})$.
For $E \in \EE$, let $\wt(E)$ denote the weight of $E$, that is the number of
tensor factors in $E$ not equal to the identity.

Let $\ket{\psi} \in (\CC^q)^{\otimes n}$ be a pure state, and
$\rho=\ketbra{\psi}$ denote its density matrix. The \emph{quantum weight
enumerator} of $\ket{\psi}$ is defined by
$$
A_i \defeq \sum_{\wt(E)=i} \tr(E\rho)\tr(E^\dagger\rho), i \in [0,n],
\quad A(x,y) \defeq \sum_{i=0}^n A_i x^{n-i}y^i.
$$
As $\ket{\psi}$ is a pure state, we have $A_0 = 1$. If $\ket{\psi}$ is
$k$-uniform, then
\cite{Huber2018AME} 
\begin{equation}
	\label{eqn:cond_vanish}
A_1=A_2=\cdots=A_k=0.
\end{equation}

Next, we recall the unitary enumerator associated with $\ket{\psi}$.
For $T \subset [n]$, let $A_T' \coloneq \tr(\rho_T^2)$.
The unitary enumerator of $\ket{\psi}$ is defined as \cite{Huber2018AME}
\begin{equation}
A_i^\prime = \sum_{\card{T} = i} A_{T}^\prime, i \in [0,n], \quad 
A^\prime(x,y) = \sum_{i=0}^n A_i^\prime x^{n-i}y^i.
\end{equation}
The unitary enumerator and the quantum weight enumerator are related as
\cite{Huber2018AME}
\begin{equation}
	\label{eqn:weight_unitary}
	A(x,y) = A^\prime(x-y,qy), \quad A^\prime(x,y) =
	A\qty(x+\frac{y}{q},\frac{y}{q}).
\end{equation}
As $\ket{\psi}$ is a pure state, by Schmidt decomposition, we have that
\cite{Huber2018AME}
\begin{equation}
A_T^\prime = A_{T^\complement}^\prime, \quad A_i^\prime = A_{n-i}^\prime,
\quad A^\prime(x,y) = A^\prime(y,x),
\end{equation}
for arbitrary $T \subset [n]$ and $i \in [0,n]$.
By the well-known lower bound of purity, we have that 
\begin{equation}
	A_T^\prime \ge \frac{1}{q^{\min(\card{T},n-\card{T})}}, \quad
	A_i^\prime \ge \frac{1}{q^{\min(i,n-i)}}\binom{n}{i},
\end{equation}
for arbitrary $T \subset [n]$ and $i \in [0,n]$. Moreover, if $\ket{\psi}$ is
$k$-uniform, by definition, we have
\begin{equation}
A_T^\prime = \frac{1}{q^{\card{T}}}, \quad
A_i^\prime = \frac{1}{q^{i}}\binom{n}{i},
\end{equation}
where $T$ is any subset of $[n]$ such that $\card{T} \le k \le \floor{n/2}$ and $i
\in [0,k]$. If $\ket{\psi}$ is $\epsilon$-approximate $k$-uniform, we have
\begin{equation}
	\label{eqn:purity_bound}
\frac{\binom{n}{i}}{q^i} \le A_i' \le \binom{n}{i}\qty(\frac{1}{q^i}+q^{k-i}\epsilon^2), 
\quad i \in [0,k].
\end{equation}

\subsection{Approach to the Scott-Type Bound for (Approximate) $k$-Uniform States}
\label{subsec:approach}
In this section, we introduce the approach to the Scott-type bound for
approximate $k$-uniform states at a high level, which is a modification of the
original approach by Zeng and Zhang \cite{Zeng2026ScottType} to the Scott-type
bound for $k$-uniform states (\autoref{theorem:generalized_Scott}). 

We first review the approach by Zeng and Zhang \cite{Zeng2026ScottType}. For
parameters $n,l,q$ as in \autoref{theorem:generalized_Scott}, the bound $k(n,q)
\le \floor{n/2} - (l+1)$ is derived by showing the non-existence of
$(\floor{n/2}-l)$-uniform states in $(\CC^q)^{\otimes n}$. Let $k \coloneq
\floor{n/2}-l$ and assume there exists a $k$-uniform state $\rho =
\ketbra{\psi}$ in $(\CC^q)^{\otimes n}$. The idea is to derive contradictions
concerning the enumerators of $\rho$, which shows that $k(n,q) \le \floor{n/2} -
(l+1)$. 

Let $A(x,y),A'(x,y)$ be the enumerators of the hypothetical $k$-uniform state
$\rho$ in $(\CC^q)^{\otimes n}$, where $k = \floor{n/2}-l$. Comparing coefficients of
\autoref{eqn:weight_unitary}, we have 
\begin{equation}
	\label{eqn:A_to_APrime_full}	
q^iA_i' = \sum_{j=0}^i A_j\binom{n-j}{i-j}, \quad i \in [0,n].
\end{equation}
As $\rho$ is $k$-uniform, we have $A_1=A_2=\dots=A_k = 0$, and thus 
\begin{equation}
	\label{eqn:A_to_APrime_k}
q^iA_i' - \binom{n}{i} = \sum_{j=k+1}^i A_j\binom{n-j}{i-j}, \quad i \in [0,n],
\end{equation}
where we use the convention that 
$\sum_{j=k+1}^i A_j\binom{n-j}{i-j} = 0$ if $i < k+1$.

There will be a slight difference depending on the parity of $n$. 
We first consider the case where $n = 2k+2l+1$ is odd. Let $m
\coloneq \floor{n/2}$. We aim to inspect the relations of
\autoref{eqn:A_to_APrime_k} for $i \in \setnd{m-1,m,m+1,m+2}$. To this end, we
rewrite these relations in terms of matrices. Let 
\begin{equation}
	\label{eqn:M_odd}
M \coloneq (M_{r,s}), \quad M_{r,s} = \binom{n-(k+s)}{m-1+r-(k+s)}, \quad r \in [0,3], \, s \in [1,l+2]
\end{equation}
where we use the convention $\binom{a}{b} = 0$ for $b < 0$ or $b > a$. Then, the
relations in \autoref{eqn:A_to_APrime_k} for $i \in \setnd{m-1,m,m+1,m+2}$ can
be written as 
\begin{equation}
	\label{eqn:matrix_exact}
M\bm{w} = \bm{u} - \bm{b},
\end{equation}
where 
\begin{align}
\bm{w}&= (A_{k+1},A_{k+2},\dots,A_{m+2})^\intercal, \label{eqn:w_odd} \\
\bm{u}&= (q^{m-1}A_{m-1}',q^{m}A_{m}',q^{m+1}A_{m+1}',q^{m+2}A_{m+2}')^\intercal, \label{eqn:u_odd} \\
\bm{b}&= \qty(\binom{n}{m-1},\binom{n}{m},\binom{n}{m+1},\binom{n}{m+2})^\intercal. \label{eqn:b_odd}
\end{align}
As entries of $\bm{u}$ share the symmetry that $A_i' = A_{n-i}'$, and the
entries of $\bm{w}$ are all non-negative. The idea is to take the advantage of
the symmetry and non-negativeness, to find $\alpha \coloneq
(\alpha_0,\alpha_1,\alpha_2,\alpha_3)^\intercal \in \RR^{4}$ such that
\begin{equation}
	\label{eqn:alpha_cond}
\alpha^\intercal \bm{u} = 0, \qand \alpha^{\intercal}M \ge 0,
\end{equation}
that is, every entry of $\alpha^{\intercal}M$ is non-negative. Then, we have, 
\begin{equation}
\bm{\alpha}^\intercal M \bm{w} = -\bm{\alpha}^\intercal \bm{b} \ge 0.
\end{equation}
Finally, if we also have $-\bm{\alpha}^\intercal \bm{b} < 0$, then we have a
contradiction. 

Now we consider the case where $\rho$ is an $\epsilon$-approximate $k$-uniform
state in $(\CC^q)^{\otimes n}$ with $k = m-l$. In this case, the vanishing
condition $A_1=\dots=A_k = 0$ fails. By \autoref{eqn:A_to_APrime_full}, the
matrix representation in \autoref{eqn:matrix_exact} of the relations of the
enumerators of $\rho$ should be corrected as 
\begin{equation}
	\label{eqn:matrix_approx}
M\bm{w} = \bm{u} - \bm{b} - \bm{c},
\end{equation}
where $M$, $\bm{w}$, $\bm{u}$, $\bm{b}$ are as above, and the newly introduced correction term 
$\bm{c}$ is defined as 
\begin{equation}
	\label{eqn:c_odd}
\bm{c} \coloneq \qty(\sum_{j=1}^{k}A_j\binom{n-j}{m-1-j},\sum_{j=1}^{k}A_j\binom{n-j}{m-j},
\sum_{j=1}^{k}A_j\binom{n-j}{m+1-j},\sum_{j=1}^{k}A_j\binom{n-j}{m+2-j})^\intercal.
\end{equation}
With $\bm{\alpha}$ satisfying \autoref{eqn:alpha_cond}, we have 
\begin{equation}
	\label{eqn:nonnegative_approx}
	\bm{\alpha}^\intercal M \bm{w} = -\bm{\alpha}^\intercal\bm{b} - \bm{\alpha}^\intercal\bm{c} \ge 0.
\end{equation}
To derive a contradiction, we again aim to show that
$-\bm{\alpha}^\intercal\bm{b} - \bm{\alpha}^\intercal\bm{c}<0$. It is relatively
simple to determine $-\bm{\alpha}^\intercal\bm{b}$. Basically, we need to handle
the other term $-\bm{\alpha}^\intercal \bm{c}$. As $-\bm{\alpha}^\intercal
\bm{c}$ depends on $\rho$, the idea is to find an upper bound $B \ge -
\bm{\alpha}^\intercal\bm{c}$ such that $B$ only depends on the parameters
$n,k,q,l,\epsilon$ and the assumption that $\rho$ is $\epsilon$-approximate
$k$-uniform. Finally, if $-\bm{\alpha}^\intercal\bm{b} + B < 0$, we have a
contradiction.

We record the choice of $\bm{\alpha}$ suggested by Zeng and Zhang \cite{Zeng2026ScottType}.
\begin{lemma}[{\cite[Claim (3.3), Eqs. (A.4), (A.5)]{Zeng2026ScottType}}]
	\label{lemma:certificate_odd}
Suppose $n = 2k+2l+1$ is odd and $l \ge 0$. Set 
$$
\alpha_{0} \coloneq -\frac{q^3(l+1)}{n-k-(l+1)}, \quad \alpha_1 \coloneq q, \quad 
\alpha_{2} \coloneq -1, \quad \alpha_{3} \coloneq \frac{l+1}{n-k-(l+1)}.
$$
Then, $\bm{\alpha}^\intercal \bm{u} = 0$, where $\bm{u}$ is defined in
\autoref{eqn:u_odd}. Moreover, if $n>2(l+1)q^2 + 2(l+1)q + 2l-1$, then
$\bm{\alpha}^\intercal M$ consists of only non-negative entries, where 
$M$ is defined in \autoref{eqn:M_odd}. 
\end{lemma}

For the case that $n = 2k+2l$ is even, the general idea is the same as above. We
just clarify the definition of the corresponding notations of
$M,\bm{w},\bm{u},\bm{b},\bm{c}$ in the following. 
In this case, we consider the relations of \autoref{eqn:A_to_APrime_full} 
for $i \in \setnd{m-2,m-1,m+1,m+2}$, where $m = \floor{n/2} = k+l$. To this end, 
let 
\begin{align}
M&\coloneq (M_{r,s}), \quad M_{r,s} \coloneq \binom{n-(k+s)}{m+r-(k+s)}, \quad 
r \in \setnd{-2,-1,1,2}, \, s \in [1,l+2], \label{eqn:M_even} \\
\bm{w} &\coloneq (A_{k+1},A_{k+2},\dots,A_{m+2})^\intercal, \label{eqn:w_even} \\
\bm{u} &\coloneq (q^{m-2}A_{m-2}',q^{m-1}A_{m-1}',q^{m+1}A_{m+1}',q^{m+2}A_{m+2}')^\intercal, 
\label{eqn:u_even} \\
\bm{b} &\coloneq \qty(\binom{n}{m-2},\binom{n}{m-1},\binom{n}{m+1},\binom{n}{m+2})^\intercal,
\label{eqn:b_even} \\
\bm{c} & \coloneq 
\qty(\sum_{j=1}^{k}A_j\binom{n-j}{m-2-j},\sum_{j=1}^{k}A_j\binom{n-j}{m-1-j},
\sum_{j=1}^{k}A_j\binom{n-j}{m+1-j},\sum_{j=1}^{k}A_j\binom{n-j}{m+2-j})^\intercal.
\label{eqn:c_even}
\end{align}
Then, we have 
$$
M\bm{w}= \bm{u}- \bm{b}- \bm{c}.
$$
It suffices to find $\bm{\alpha} =
(\alpha_0,\alpha_1,\alpha_2,\alpha_3)^\intercal$ such that
$\bm{\alpha}^\intercal \bm{u} = 0$, $\bm{\alpha}^\intercal M$ consists of only
non-negative entries and $-\bm{\alpha}^\intercal(\bm{b} + \bm{c}) < 0$, which is
a contradiction.

Again, as suggested by Zeng and Zhang \cite{Zeng2026ScottType}, we will use 
the following choice of $\bm{\alpha}$.
\begin{lemma}[{\cite[Claim (3.1), Eqs. (3.14), (3.15)]{Zeng2026ScottType}}]
	\label{lemma:certificate_even}
Suppose $n = 2k+2l$ is even and $l \ge 0$. 
Set 
$$
\alpha_{0} \coloneq -\frac{q^4(l+1)}{n-k-(l+1)}, \quad \alpha_{1} \coloneq q^2, \quad
\quad \alpha_{2} \coloneq -1, \quad \alpha_{3} \coloneq \frac{l+1}{n-k-(l+1)}.
$$
Then, $\bm{\alpha}^\intercal \bm{u} = 0$, where $\bm{u}$ is defined in
\autoref{eqn:u_even}. Moreover, if $n > 2(l+1)q^2 + 2l-2$, then
$\bm{\alpha}^\intercal M$ consists of only non-negative entries, where $M$ is
defined in \autoref{eqn:M_even}.
\end{lemma}

We finish this section with the following remark on
\autoref{lemma:certificate_odd} and \autoref{lemma:certificate_even}. The
statement that $\bm{\alpha}^\intercal \bm{u} = 0$ can be shown immediately, by
the symmetry that $A_i' = A_{n-i}'$. Strictly speaking, the non-negativeness of
entries of $\bm{\alpha}^\intercal M$ is only shown for $l \ge 3$ in
\cite{Zeng2026ScottType}. As the matrix $M$ is of size $4 \times (l+2)$, for $l
= 0,1,2$, it can be directly checked by pure calculation that
$\bm{\alpha}^\intercal M$ consists of only non-negative entries.
\section{Scott-Type Bound for Approximate $k$-Uniform States}
\label{sec:approx_scott}
In this section, following the approach introduced in \autoref{subsec:approach},
we extend the Scott-type bound to approximate $k$-uniform states. 
\begin{theorem}[Scott-Type Bound for Approximate $k$-Uniform States]
\label{theorem:approx_generalized_Scott}
Suppose there is an $\epsilon$-approximate $k$-uniform state in
$(\CC^q)^{\otimes n}$, where $k = \floor{n/2}-l$ with $l \ge 0$, $q \ge 2$ and
$\epsilon \ge 0$.
\begin{enumerate}[label=(\roman*)]
\item If $n=2k+2l+1$ is odd and $n > 2(l+1)q^2 + 2(l+1)q + 2l-1$, then 
$$
\epsilon^2\ge\frac{(l+2)(q-1)(k+l+2-(l+1)(q^2+q+1))}{(k+l+2)q^k\binom{k+l+1}{k}} > 0.
$$
\item If $n=2k+2l$ is even and $n > 2(l+1)q^2 + 2l-2$,
then
$$
\epsilon^2\ge\frac{(l+2)(q^2-1)(k+l+2-(l+1)(q^2+1))}{(k+l+2)q^k\binom{k+l+1}{k}} > 0.
$$
\end{enumerate}
\end{theorem}
\begin{proof}
We only prove (i) here. The proof for (ii) is similar to that of (i), which can
be found in Appendix \ref{appsec:pf_even}.

Assume $n=2k+2l+1$ is odd and $\rho$ is an $\epsilon$-approximate $k$-uniform
state in $(\CC^q)^{\otimes n}$. Let $M,\bm{w},\bm{u},\bm{b},\bm{c}$ be defined
as in Eqs. \ref{eqn:M_odd}, \ref{eqn:w_odd}, \ref{eqn:u_odd}, \ref{eqn:b_odd},
\ref{eqn:c_odd} respectively, and $\bm{\alpha}$ be defined as in
\autoref{lemma:certificate_odd}. By \autoref{eqn:matrix_approx} and
\autoref{lemma:certificate_odd}, we have
\begin{equation}
    \label{eqn:approx_Scott_gap}
\bm{\alpha}^\intercal\bm{b}
\le-\bm{\alpha}^\intercal\bm{c}.
\end{equation}
For the left-hand side of \autoref{eqn:approx_Scott_gap}, we have
\begin{align}
\bm{\alpha}^\intercal\bm{b}
&=-\frac{(l+1)q^3}{k+l}\binom{n}{k+l-1}+q\binom{n}{k+l}-\binom{n}{k+l+1}
+\frac{l+1}{k+l}\binom{n}{k+l+2} \notag\\
&=(q-1)\binom{n}{k+l+1}-\frac{(l+1)(q^3-1)}{k+l}\binom{n}{k+l+2} \notag\\
&=(q-1)\binom{n}{k+l+1}\qty(1-\frac{(l+1)(q^2+q+1)}{k+l+2})>0, \label{eqn:LHS}
\end{align}
where the inequality follows from the assumption that
$n>2(l+1)q^2+2(l+1)q+2l-1$. We next find an upper bound on the right-hand side of
\autoref{eqn:approx_Scott_gap}, which only depends on the assumption of $\epsilon$-approximate 
$k$-uniformity. Note that 
\begin{multline*}
-\bm{\alpha}^\intercal\bm{c}=
\sum_{j=1}^k A_j\qty(\frac{(l+1)q^3}{k+l}\binom{n-j}{k+l-1-j}-q\binom{n-j}{k+l-j}) + \\
\sum_{j=1}^k A_j\qty(\binom{n-j}{k+l+1-j}-\frac{l+1}{k+l}\binom{n-j}{k+l+2-j}).
\end{multline*}
For $j\in[k]$, let
\begin{align*}
X_j&\coloneq\frac{(l+1)q^3}{k+l}\binom{n-j}{k+l-1-j}-q\binom{n-j}{k+l-j},\\
Y_j&\coloneq\binom{n-j}{k+l+1-j}-\frac{l+1}{k+l}\binom{n-j}{k+l+2-j},
\end{align*}
denote the coefficients of $A_j$ in the summands of $-\bm{\alpha}^\intercal
\bm{c}$. We derive upper bounds on $X_j,Y_j$. Note that for
$j\in[k]$, we have
\begin{equation}
    \label{eqn:X_ub}    
X_j=q\binom{n-j}{k+l-j}\qty(\frac{(l+1)q^2(k+l-j)}{(k+l)(k+l+2)}-1)
\le q\binom{n-j}{k+l-j}\qty(\frac{(l+1)q^2}{k+l+2}-1)<0,
\end{equation}
where the last inequality follows from the assumption that
$n>2(l+1)q^2+2(l+1)q+2l-1$.
Similarly, for $j\in[k]$, we have
\begin{align}
Y_j&=\binom{n-j}{k+l+1-j}\qty(1-\frac{l+1}{k+l+2-j}) 
=\binom{n-j}{k+l+1-j}\frac{k+1-j}{k+l+2-j} \notag\\
&=\frac{\binom{n-j}{k-j}\binom{n-k}{l+1}}{\binom{k+l+1-j}{k-j}}\frac{k+1-j}{k+l+2-j}
=\frac{\binom{n-j}{k-j}\binom{n-k}{l+1}}{\binom{k+l+1-j}{l+1}}\frac{k+1-j}{k+l+2-j} \notag\\
&=\frac{\binom{n-k}{l+1}}{\binom{k+l+2-j}{l+1}}\binom{n-j}{k-j}
\le\frac{1}{l+2}\binom{n-k}{l+1}\binom{n-j}{k-j}. \label{eqn:Y_ub}
\end{align}
Since $A_j\ge0$ for all $j\in[0,n]$, combining 
Eqs. \ref{eqn:approx_Scott_gap}, \ref{eqn:LHS}, \ref{eqn:X_ub}, \ref{eqn:Y_ub}, we have
\begin{multline*}
(q-1)\binom{n}{k+l+1}\qty(1-\frac{(l+1)(q^2+q+1)}{k+l+2}) = \bm{\alpha}^\intercal \bm{b}  \\
\le-\bm{\alpha}^\intercal\bm{c}=\sum_{j=1}^k A_j(X_j+Y_j) 
\le\frac{1}{l+2}\binom{n-k}{l+1}\sum_{j=1}^k\binom{n-j}{k-j}A_j.
\end{multline*}
By \autoref{eqn:A_to_APrime_full} and \autoref{eqn:purity_bound},
we have
\begin{equation}
    \label{eqn:APrime_ub}
\sum_{j=1}^{k}\binom{n-j}{k-j}A_j=q^kA'_k-\binom{n}{k}\le q^k\binom{n}{k}\epsilon^2.
\end{equation}
We conclude that
$$
(q-1)\binom{n}{k+l+1}\qty(1-\frac{(l+1)(q^2+q+1)}{k+l+2})
\le \frac{1}{l+2}\binom{n-k}{l+1}q^k\binom{n}{k}\epsilon^2.
$$
The lower bound for $\epsilon^2$ in (i) can be derived immediately with some
simplification.
\end{proof}

\section{Conclusion}
\label{sec:conclusion}
We extended the Scott-type bound to $\epsilon$-approximate $k$-uniform states. 
It might be interesting to consider the generalization of other 
well-studied bounds for $k$-uniform states to approximate $k$-uniform states.

\section*{Acknowledgements}
GPT 5.6 (OpenAI) assisted the proof of  
\autoref{theorem:approx_generalized_Scott}. The author
independently wrote and examined the whole paper, and take full responsibility
for the correctness and integrality.

\appendices
\section{Proof of \autoref{theorem:approx_generalized_Scott} (ii)}
\label{appsec:pf_even}
Assume $n=2k+2l$ is even and $\rho$ is an $\epsilon$-approximate $k$-uniform
state in $(\CC^q)^{\otimes n}$. Let $M,\bm{w},\bm{u},\bm{b},\bm{c}$ be defined
as in Eqs. \ref{eqn:M_even}, \ref{eqn:w_even}, \ref{eqn:u_even},
\ref{eqn:b_even}, \ref{eqn:c_even} respectively, and $\bm{\alpha}$ be defined as
in \autoref{lemma:certificate_even}. Then, we have
\begin{equation}
    \label{eqn:approx_Scott_gap_even}
\bm{\alpha}^\intercal\bm{b}
\le-\bm{\alpha}^\intercal\bm{c}.
\end{equation}
For the left-hand side of \autoref{eqn:approx_Scott_gap_even}, we have
\begin{align}
\bm{\alpha}^\intercal\bm{b}
&=-\frac{(l+1)q^4}{k+l-1}\binom{n}{k+l-2}
+q^2\binom{n}{k+l-1}-\binom{n}{k+l+1}
+\frac{l+1}{k+l-1}\binom{n}{k+l+2} \notag\\
&=(q^2-1)\binom{n}{k+l+1}
-\frac{(l+1)(q^4-1)}{k+l-1}\binom{n}{k+l+2} \notag\\
&=(q^2-1)\binom{n}{k+l+1}
\qty(1-\frac{(l+1)(q^2+1)}{k+l+2})>0,
\label{eqn:LHS_even}
\end{align}
where the inequality follows from the assumption that
$n>2(l+1)q^2+2l-2$. We next derive an upper bound on the right-hand side of  
\autoref{eqn:approx_Scott_gap_even}, which depends only on the assumption that 
$\rho$ is $\epsilon$-approximate $k$-uniform. Note that 
\begin{multline*}
-\bm{\alpha}^\intercal\bm{c}=
\sum_{j=1}^k A_j\qty(
\frac{(l+1)q^4}{k+l-1}\binom{n-j}{k+l-2-j}
-q^2\binom{n-j}{k+l-1-j}) + \\
\sum_{j=1}^k A_j\qty(
\binom{n-j}{k+l+1-j}
-\frac{l+1}{k+l-1}\binom{n-j}{k+l+2-j}).
\end{multline*}
For $j\in[k]$, let
\begin{align*}
X_j&\coloneq
\frac{(l+1)q^4}{k+l-1}\binom{n-j}{k+l-2-j}
-q^2\binom{n-j}{k+l-1-j},\\
Y_j&\coloneq
\binom{n-j}{k+l+1-j}
-\frac{l+1}{k+l-1}\binom{n-j}{k+l+2-j}.
\end{align*}
Then, $-\bm{\alpha}^\intercal\bm{c}=\sum_{j=1}^k A_j(X_j+Y_j)$, and 
we derive upper bounds on $X_j,Y_j$. Note that for
$j\in[k]$, we have
\begin{multline}
    \label{eqn:X_ub_even}
X_j=q^2\binom{n-j}{k+l-1-j}
\qty(\frac{(l+1)q^2(k+l-1-j)}{(k+l-1)(k+l+2)}-1) \le \\
q^2\binom{n-j}{k+l-1-j}\qty(\frac{(l+1)q^2}{k+l+2}-1) \le 0.      
\end{multline}
Similarly, for $j\in[k]$, we have
\begin{align}
Y_j&=\binom{n-j}{k+l+1-j}
\qty(1-\frac{l+1}{k+l+2-j})
=\binom{n-j}{k+l+1-j}\frac{k+1-j}{k+l+2-j}
\notag\\
&=\frac{\binom{n-j}{k-j}\binom{n-k}{l+1}}
{\binom{k+l+1-j}{k-j}}\frac{k+1-j}{k+l+2-j}
=\frac{\binom{n-j}{k-j}\binom{n-k}{l+1}}
{\binom{k+l+1-j}{l+1}}\frac{k+1-j}{k+l+2-j}
\notag\\
&=\frac{\binom{n-k}{l+1}}{\binom{k+l+2-j}{l+1}}
\binom{n-j}{k-j}
\le\frac{1}{l+2}\binom{n-k}{l+1}\binom{n-j}{k-j}.
\label{eqn:Y_ub_even}
\end{align}
Since $A_j\ge0$ for all $j\in[0,n]$, combining
Eqs. \ref{eqn:approx_Scott_gap_even}, \ref{eqn:LHS_even},
\ref{eqn:X_ub_even}, \ref{eqn:Y_ub_even}, we have
\begin{multline*}
(q^2-1)\binom{n}{k+l+1}
\qty(1-\frac{(l+1)(q^2+1)}{k+l+2})
=\bm{\alpha}^\intercal\bm{b}\\
\le-\bm{\alpha}^\intercal\bm{c}
=\sum_{j=1}^k A_j(X_j+Y_j)
\le\frac{1}{l+2}\binom{n-k}{l+1}
\sum_{j=1}^k\binom{n-j}{k-j}A_j.
\end{multline*}
By \autoref{eqn:A_to_APrime_full} and \autoref{eqn:purity_bound},
we have
\begin{equation}
    \label{eqn:APrime_ub_even}
\sum_{j=1}^{k}\binom{n-j}{k-j}A_j
=q^kA'_k-\binom{n}{k}
\le q^k\binom{n}{k}\epsilon^2.
\end{equation}
We conclude that
$$
(q^2-1)\binom{n}{k+l+1}
\qty(1-\frac{(l+1)(q^2+1)}{k+l+2})
\le\frac{1}{l+2}\binom{n-k}{l+1}
q^k\binom{n}{k}\epsilon^2.
$$
The lower bound for $\epsilon^2$ in (ii) can be derived immediately with some
simplification.

\bibliographystyle{IEEEtran}
\bibliography{bib.bib}			
\end{document}